\RequirePackage[T1]{fontenc}
\documentclass[10pt,conference,letterpaper]{IEEEtran}
\usepackage{fontspec}
\newfontfamily\han{FandolSong-Regular.otf}
\providecommand{\han}{}
\usepackage{amsmath,booktabs,graphicx,cite,tikz}
\usetikzlibrary{arrows.meta,positioning,calc}
\usepackage[unicode,hidelinks]{hyperref}
\hypersetup{pdftitle={Zhima Lake: A Configurable Out-of-Order LoongArch Processor Family with SMT for FPGAs},pdfauthor={Junfeng Lu (陆俊峰)},pdfsubject={Computer Architecture}}
\newcommand{\code}[1]{\texttt{#1}}
\newcommand{\mult}{\ensuremath{\times}}
\makeatletter\let\rowfile\@@input\makeatother
\definecolor{ink}{HTML}{193047}
\definecolor{slate}{HTML}{50667B}
\definecolor{sea}{HTML}{007A70}
\definecolor{ocean}{HTML}{225EAC}
\definecolor{rust}{HTML}{B24C18}
\definecolor{plum}{HTML}{6947A0}
\definecolor{mist}{HTML}{EFF4F9}
\definecolor{grid}{HTML}{D3DEE7}
\tikzset{
  blk/.style={draw=ocean!70,fill=ocean!7,text=ink,rounded corners=1.3pt,minimum height=5.5mm,align=center,font=\footnotesize\sffamily},
  common/.style={blk,draw=sea,fill=sea!10},
  mem/.style={blk,draw=rust!85,fill=rust!9},
  arr/.style={-Stealth,draw=slate,semithick},
  fl/.style={arr,draw=sea},
  lab/.style={font=\footnotesize\sffamily,align=center,text=ink},
  plot/.style={every node/.style={font=\footnotesize\sffamily,inner sep=2pt,text=ink}}
}
\title{\fontsize{21}{25}\selectfont Zhima Lake: A Configurable Out-of-Order LoongArch\\Processor Family with SMT for FPGAs}
\author{\IEEEauthorblockN{Junfeng Lu\enspace {\han 陆俊峰}}
\IEEEauthorblockA{Peking University\\
\href{mailto:lujunfeng@junfeng.lu}{\texttt{lujunfeng@junfeng.lu}}\\[2pt]
\href{https://github.com/SandevistanHDL/zhima-lake}{\textcolor{ocean}{\texttt{github.com/SandevistanHDL/zhima-lake}}}}}
\begin{document}
\maketitle
\begin{abstract}
An FPGA prototype lets researchers measure the hardware cost of a
microarchitectural change alongside its effect on program execution.
A wide out-of-order core can consume much of the device before the
researcher adds caches, memory controllers or a second core.
We present Zhima Lake, a configurable family of four-wide out-of-order
32-bit LoongArch processors. One SpinalHDL generator produces four
configurations, from a single hardware thread to two coherent cores
with two-way simultaneous multithreading (SMT).
The single-thread processor occupies 56,461 lookup tables including a
512\,KiB L2 cache. Across ten short integer workloads, its geometric mean
throughput per cycle falls between BOOM Medium and Large in both
generations tested and exceeds OpenC910 by 9.2\%. Combining simulated
cycle counts with processor-only routed clocks yields a projected
task rate 2.01 times that of BOOM v3 Medium.
All four configurations run Linux on an Artix-7 XC7A200T board with
8\,MiB of SRAM, at 120\,MHz for the single-thread system and 80\,MHz
for the four-thread system. On the latter, four workers running a
local CoreMark port under Linux deliver 2.68 times the measured
aggregate throughput of one worker on the same hardware.
\end{abstract}
\begin{IEEEkeywords}
processor generators, FPGA, LoongArch, out-of-order execution,
microarchitecture evaluation
\end{IEEEkeywords}

\section{Introduction}
How much out-of-order execution can a researcher put on a single
FPGA and still leave space for the experiment? A larger instruction
window may expose more independent work. It also changes the storage
needed for in-flight instructions and the logic that tracks their
dependencies. A cycle-level simulator can estimate the cycles saved
\cite{desikan}. A register-transfer level (RTL) implementation lets
the researcher synthesize the same change, measure the resources
it consumes and determine whether the cycle savings translate to a
shorter run time.

The choice of baseline determines which changes are practical.
An in-order core leaves ample space on a modest device but cannot
show how a scheduling policy interacts with speculative loads or
branch recovery. At the other extreme, even one BOOM Large tile
or one integer OpenC910 core exceeds the 134,600 lookup tables (LUTs)
of our Artix-7 XC7A200T in synthesis. Between these extremes, a
useful baseline must also let a researcher change a queue depth
without manually tracing every signal that carries its index.

\begin{figure}[!ht]
\centering
\begin{tikzpicture}[x=1cm,y=1cm,plot]
\foreach \x/\title in {0.51/Profile,2.18/Topology,4.36/LUTs,6.20/RAM,7.88/Clock}{
  \node[font=\sffamily\footnotesize\bfseries] at (\x,.52) {\title};
}
\newcommand{\profileplot}[6]{
  \pgfmathsetmacro{\y}{-.70*#1}
  \node[font=\sffamily\bfseries\footnotesize] at (.51,\y) {#2};
  \foreach \j in {1,...,#3}{
    \pgfmathsetmacro{\cx}{2.18+1.04*(\j-(#3+1)/2)}
    \draw[draw=ocean,rounded corners=1.6pt,fill=ocean!6] (\cx-.476,\y-.25) rectangle (\cx+.476,\y+.25);
    \foreach \i in {1,...,#4}{
      \pgfmathsetmacro{\px}{\cx+.425*(\i-(#4+1)/2)}
      \fill[ocean,rounded corners=1pt] (\px-.166,\y-.154) rectangle (\px+.166,\y+.154);
    }
  }
  \foreach \x/\v/\col in {3.42/#5/sea,5.36/#6/plum}{
    \fill[mist] (\x,\y-.095) rectangle (\x+1.04,\y+.095);
    \fill[\col] (\x,\y-.095) rectangle ({\x+1.04*\v/100},\y+.095);
    \node[anchor=west] at (\x+1.07,\y) {\v\%};
  }
}
\input{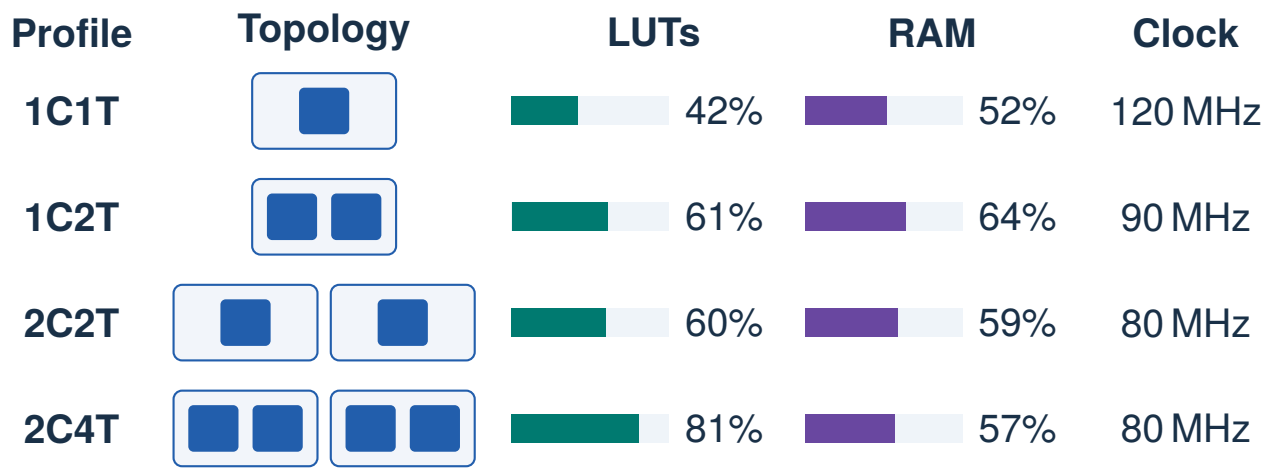}
\end{tikzpicture}
\caption{One generator, four Linux systems. Each box represents a
four-wide core and each square a hardware context. Bars show the
share of XC7A200T LUTs and block RAM used by the synthesized processor
including L2. Clocks are for the routed SRAM systems.}
\label{family}
\end{figure}

We present \emph{Zhima Lake}, a family of four-wide out-of-order
LoongArch processors. Each configuration retains a decoupled front
end, register renaming, speculative load execution and a banked L2.
The generator varies the instruction window and cache capacities
as it adds logical CPUs (Fig.~\ref{family}). A researcher can start
with one core, change its scheduling structures and take the resulting
processor through Linux boot on the same board. The same code also
supports experiments with two coherent cores or simultaneous
multithreading (SMT).

We evaluate the family at three levels.
\begin{itemize}
\item \textit{Execution engine.} We compare ten integer workloads
against eight BOOM configurations and OpenC910. Relative to BOOM v3
Medium, the single-thread processor uses 37.4\% fewer LUTs and 142 more
block RAM tiles, and completes 10.7\% more work per cycle.
\item \textit{Configuration.} We compare the four builds at equal
clocks and at their board frequencies. The single-thread and
four-thread builds lead on six and four programs, respectively,
when we account for frequency.
\item \textit{System.} We route all four processors with SRAM and
DDR3 interfaces and run Linux on the SRAM board. A case study on a
fixed dual-core build relates changes in execution time to observed
cache-line transfers.
\end{itemize}

\section{Related Work}
\subsection{Which Experiments Fit on One Device?}
FPGA simulation infrastructure such as FireSim accelerates detailed
models \cite{firesim}. We target direct implementation, where a
processor, its cache hierarchy and board interfaces must all fit
on one device. Rocket Chip supplies scalar in-order cores and a
configurable coherent memory system \cite{rocket,rocketdoc}.
Four such cores fit our logic budget. For an experiment on how
many younger instructions can execute while a load misses in the
cache, BOOM supplies an out-of-order window within Chipyard
\cite{boom,boomrtl,chipyard}. Its Small through Mega configurations
span four decode widths. The Small and Medium tiles fit the LUT
budget, while Large and Mega exceed it even before adding the shared
L2 (Table~\ref{ref}).

OpenC910 provides superscalar execution and coherent multiprocessing
\cite{c910,openc910}. Consider changing the depth of the reorder
buffer (ROB). The Verilog includes configuration macros, but the
creation and read pointers in \code{ct\_rtu\_rob.v} have explicit
64-bit widths. Changing the depth requires following those declarations
through their consumers. Generators such as BOOM can propagate a
depth parameter across those interfaces \cite{chisel,boomrtl}.
Section~\ref{arch} traces an example in Zhima Lake.

RSD and NaxRiscv target out-of-order RISC-V execution on FPGAs
\cite{rsd,nax}. Among LoongArch projects, Wired combines dual-issue
out-of-order execution with coherent multiprocessing \cite{wired}.
The three-wide YeXiHuCore \cite{yx} runs the same LA32R binaries as
Zhima Lake, providing a control for the cross-ISA performance comparison.

\subsection{Sharing Execution Resources}
Hirata et al.\ studied issuing instructions from multiple threads in
one cycle \cite{hirata}. Tullsen et al.\ examined how fetch and issue
policies affect SMT throughput on wide superscalar machines
\cite{smt,smtissue}. In open RTL, OpenSPARC T2 can pick one instruction
from each of two thread groups in a cycle while preserving issue order
within each thread \cite{t2}. OpenPOWER A2O and VROOM describe
out-of-order pipelines with two-thread support \cite{a2o,vroom}.
A2O reports FPGA results for a single thread. The case study in
Section~\ref{case} uses two coherent cores and directly observes
instructions issuing from both contexts on one core in the same cycle.

\section{Processor Organization}
\label{arch}
\subsection{What Changes Between Configurations?}
All four processors fetch, dispatch and issue up to four instructions
per core per cycle. Their common 32-bit AXI3 interface lets the board
wrapper accept any configuration. Each implements the LA32S integer
instruction set \cite{la} with a soft-float ABI and aligned accesses.
In $m$C$n$T, $m$ counts physical cores and $n$ counts logical CPUs.

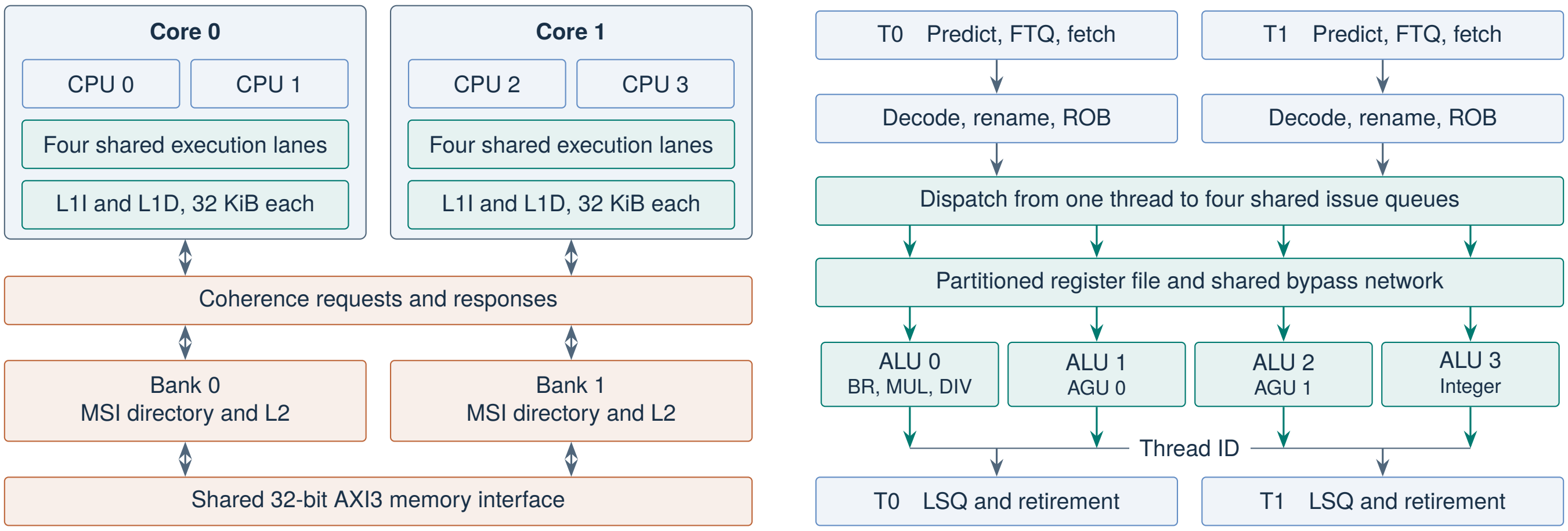
\begin{figure*}[t]\centering
\begin{minipage}[t]{.49\textwidth}\centering
\begin{tikzpicture}[x=1cm,y=1cm]
\foreach \x/\k/\a/\b in {0/0/0/1,4.4/1/2/3}{
  \draw[rounded corners=2pt,draw=slate,fill=mist] (\x-2.06,.29) rectangle (\x+2.06,-2.37);
  \node[lab] at (\x,0) {\textbf{Core \k}};
  \foreach \off/\id in {-.96/\a,.96/\b}{
    \node[blk,minimum width=1.79cm] at (\x+\off,-.60) {CPU \id};
  }
  \node[common,minimum width=3.72cm] at (\x,-1.29) {Four shared execution lanes};
  \node[common,minimum width=3.72cm] at (\x,-1.98) {L1I and L1D, 32 KiB each};
  \draw[Stealth-Stealth,slate,semithick] (\x,-2.37)--(\x,-2.79);
}
\node[mem,minimum width=8.52cm] at (2.2,-3.07) {Coherence requests and responses};
\foreach \x/\k in {0/0,4.4/1}{
  \draw[Stealth-Stealth,slate,semithick] (\x,-3.35)--(\x,-3.75);
  \node[mem,minimum width=4.12cm,minimum height=.92cm] at (\x,-4.215) {Bank \k\\ MSI directory and L2};
  \draw[Stealth-Stealth,slate,semithick] (\x,-4.68)--(\x,-5.08);
}
\node[mem,minimum width=8.52cm] at (2.2,-5.36) {Shared 32-bit AXI3 memory interface};
\end{tikzpicture}\par
(a) Two coherent cores and two L2 banks.
\end{minipage}\hfill
\begin{minipage}[t]{.49\textwidth}\centering
\begin{tikzpicture}[x=1cm,y=1.08cm]
\foreach \x/\t in {0/0,4.4/1}{
  \node[blk,minimum width=4.12cm] (f\t) at (\x,0) {T\t\quad Predict, FTQ, fetch};
  \node[blk,minimum width=4.12cm] (r\t) at (\x,-.88) {Decode, rename, ROB};
  \node[blk,minimum width=4.12cm] (c\t) at (\x,-4.92) {T\t\quad LSQ and retirement};
  \draw[arr] (f\t)--(r\t);
  \draw[arr] (r\t.south)--(\x,-1.49);
  \draw[arr] (\x,-4.36)--(c\t.north);
}
\node[common,minimum width=8.52cm] at (2.2,-1.75) {Dispatch from one thread to four shared issue queues};
\node[common,minimum width=8.52cm] at (2.2,-2.61) {Partitioned register file and shared bypass network};
\foreach \x/\n/\e in {-.99/0/{BR, MUL, DIV},1.14/1/{AGU 0},3.27/2/{AGU 1},5.40/3/{Integer}}{
  \draw[fl] (\x,-2.005)--(\x,-2.35);
  \node[common,minimum width=2.02cm,inner sep=1pt,minimum height=7.3mm] (u\n) at (\x,-3.58) {ALU \n\\[-1pt]\scriptsize\e};
  \draw[fl] (\x,-2.865)--(u\n.north);
  \draw[fl] (u\n.south)--(\x,-4.36);
}
\draw[slate] (-.99,-4.36)--(5.40,-4.36);
\node[lab,fill=white] at (2.2,-4.36) {Thread ID};
\end{tikzpicture}
\par (b) Inside one SMT core.
\end{minipage}
\caption{Organization of 2C4T. Blue identifies thread state, green the core pipeline and L1 caches, and orange the shared memory system. Each context has its own fetch target queue
(FTQ), rename map, ROB and load/store queues (LSQ). The four integer
lanes share a total issue budget of four, including the branch (BR),
multiply, divide and address generation (AGU) operations shown.}
\label{core}
\end{figure*}

The two ways to build a two-CPU system illustrate the choices in
Table~\ref{profiles}. The 1C2T design retains the 60-slot instruction
window of 1C1T for each context. The 2C2T design gives each CPU
a separate execution engine and private L1 caches, with 32 slots per
window. Figure~\ref{core} shows how 2C4T combines both forms of
parallelism. Each core contributes one client to the coherence
directory regardless of the number of active threads.

\begin{table}[t]
\caption{Processor configurations. Cache sizes are in KiB. Each reorder buffer (ROB) row holds up to four instructions.}
\label{profiles}\centering\footnotesize
\begin{tabular*}{\linewidth}{@{\extracolsep{\fill}}lrrrr@{}}
\toprule
Parameter & 1C1T & 1C2T & 2C2T & 2C4T\\
\midrule
Contexts per core & 1&2&1&2\\
ROB rows per thread &15&15&8&8\\
Physical names per thread &96&96&96&96\\
Load / store slots per thread &12/12&12/12&6/6&4/4\\
Fetch target entries per thread &32&32&32&32\\
Issue slots per core &32&32&24&16\\
Integer lanes per core &4&4&4&4\\
L1 instruction / data per core &32/64&32/32&32/32&32/32\\
L2 capacity per system &512&512&256&256\\
CPU clock target (MHz) &120&90&80&80\\
\bottomrule
\end{tabular*}
\end{table}

The generator takes core count, contexts per core, ROB rows per
thread, issue slots per lane, memory queue depth per thread and
clock metadata from \code{Profile.scala}. Cache sizes and predictor
capacities follow from topology. For example, the single-thread configuration
uses a 64\,KiB L1D and the other three use 32\,KiB per core.
Section~\ref{parallel} compares the configurations as built.
Section~\ref{case} holds the hardware fixed to isolate placement.

A change to ROB depth illustrates how a parameter crosses module
boundaries. Reducing the number of four-instruction rows from 15 to
8 reduces the slot count from 60 to 32. Completion tags shrink from
six bits to five at the scheduler, integer lanes, memory window and
multiply/divide interface. The renamed instruction payload retains
the same width in all four configurations.

\subsection{Prediction Ahead of Instruction Fetch}
Each context can predict past a stalled instruction cache until its
32-entry FTQ fills \cite{ftq}. In the BOOM revisions we evaluate,
prediction and the initial cache request use the same program counter
(PC) and the FTQ receives a bundle downstream \cite{boomrtl}.
In Zhima Lake the queue supplies addresses to the instruction cache,
as in the organization described for XiangShan \cite{xs}.

\begin{figure}[!ht]\centering
\begin{tikzpicture}[x=1cm,y=1cm,plot]
\node[blk,minimum width=2.02cm] (p) at (1.05,.17) {Predictor};
\node[common,minimum width=2.4cm] (q) at (4.22,.17) {32-entry FTQ};
\node[mem,minimum width=2.20cm] (c) at (7.33,.17) {L1 I-cache};
\draw[arr] (p)--(q);
\draw[arr] (q)--(c);
\draw[arr,ocean] (p.north)--++(0,.33) -| (c.north);
\node[fill=white,text=ocean] at (4.22,.78) {Direct request when no older request is waiting};
\node[anchor=west] at (0,-.57) {\textbf{Older}};
\draw[arr] (1.08,-.57)--(7,-.57);
\node[anchor=east] at (8.44,-.57) {\textbf{Younger}};
\foreach \i/\t/\shadeid in {0/A/sea,1/B/sea,2/C/rust,3/D/ocean,4/E/ocean,5/F/ocean}{
  \node[minimum width=1.32cm,minimum height=.48cm,rounded corners=1.25pt,draw=\shadeid,fill=\shadeid!10,text=\shadeid] at ({.71+1.405*\i},-1.07) {\textbf{\t}};
}
\foreach \a/\b/\tx/\col in {.06/2.77/{Fetched, held\\until retirement}/sea,2.87/4.17/{Awaiting\\data}/rust,4.28/8.38/{Predicted, waiting\\for cache acceptance}/ocean}{
  \draw[\col] (\a,-1.39)--(\a,-1.47)--(\b,-1.47)--(\b,-1.39);
  \node[align=center,text=\col,anchor=north] at ({(\a+\b)/2},-1.50) {\tx};
}
\end{tikzpicture}
\caption{Prediction can continue during a fetch stall. In this
illustrative snapshot, the cache has accepted C and is holding off
the next request. The predictor has already supplied D through F.
Each letter denotes a fetch target, which can cover several instructions.}
\label{ftq}
\end{figure}
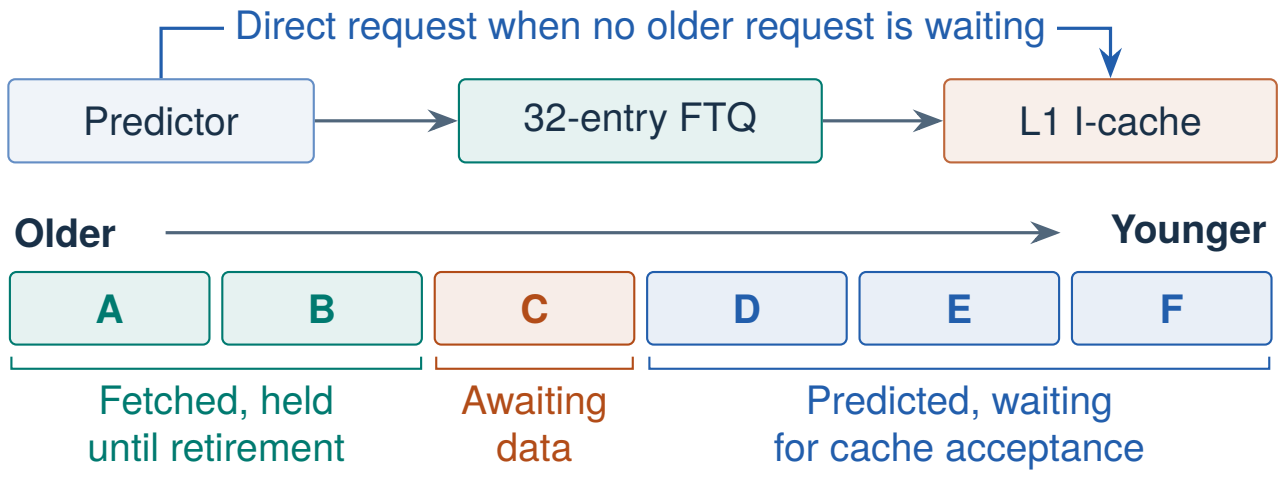

Separate pointers track prediction, request acceptance, response
association and retirement (Fig.~\ref{ftq}). A new prediction can drive the cache
directly when no earlier request is waiting. Its entry remains
allocated through retirement for training and recovery. A local
correction preserves the checked packet and discards younger
predictions. A back-end redirect takes priority over a local correction.

A branch target buffer and speculative return stack predict targets
\cite{btb,ras}. Partially tagged tables use geometric history lengths
\cite{tage}. The first three configurations use six histories spanning
4 to 256 branches. The 2C4T configuration uses four spanning 4 to 48.
A four-packet buffer forms groups of up to four instructions with at
most two memory operations and one operation requiring the branch or
multiply/divide port. Groups may straddle packet boundaries, so each
packet carries an end marker that triggers the release of its FTQ
entry at retirement.

\subsection{Renaming and Recovery}
The scheduler and execution lanes exchange a 42-bit instruction
payload. At decode, seven operation bits, three five-bit register
fields and fourteen immediate bits occupy 36 bits. Longer immediates
borrow unused fields. For example, a conditional branch with two
register sources carries displacement bits in the destination field.
Renaming replaces the register indices with seven-bit physical names.
The issue queue stores this payload together with its ROB index.
An entry therefore carries 48 bits of instruction and index data
in 1C1T and 47 bits in 2C4T. Thread identity and readiness are
separate from this count.

Each thread maps architectural registers into its own set of 96
physical names \cite{tomasulo,r10k}. Within a dispatch group, a
consumer takes the most recent preceding mapping of its source.
A mispredicted branch can split that group, leaving some of its writes
live. To preserve them, recovery restores the rename checkpoint for
the row and applies the surviving prefix \cite{repair}. The ROB tracks
completion and liveness per slot. A retirement grant removes an eligible
prefix of one thread's oldest row and releases superseded names
\cite{rob}.

\subsection{Scheduling Across Four Lanes}
Each issue queue selects one ready operation for its lane \cite{issue}.
This limits the candidates considered by each selector. It also
means that two ready operations in one queue can contend even when
another lane is idle. All four lanes execute integer arithmetic.
Branches compete with multiplies and divides on lane 0, and address
generation takes an issue slot on lane 1 or 2. A branch and two
address operations therefore leave one slot for an independent add.
On an SMT core, dispatch accepts a group from one thread per cycle,
while issue can select operations from both threads \cite{smtissue}.

A thread bit selects a static partition of the physical register file.
A thread cannot borrow unused names from its sibling. This also lets
both threads use the same local name or ROB index at once. Bypass,
writeback and cancellation distinguish these operations by owner, so
a redirect in one thread leaves the other's in-flight operations live.

\subsection{Memory Ordering Within a Thread}
An older store can forward bytes to a younger load in the same
thread. A sibling observes the store through the shared data cache.
Each thread has separate load and store queues for tracking these
dependencies. Loads may execute before all older store addresses
resolve \cite{lsq}, but must pass ordering checks before publishing
a result. A conflict can trigger a retry. A store retains its data
and age after retirement until it drains. A canceled load awaiting
a response keeps its queue identifier until the response arrives.
Consequently, an outstanding request can occupy a slot even after
recovery has removed its instruction from the ROB.

\subsection{Ownership Across Cores}
In 2C4T, alternating stores from CPUs 0 and 1 can hit the same
writable L1D line. Alternating stores from CPUs 0 and 2 require
write permission to move between L1Ds. Each bank keeps a directory
\cite{directory} that mirrors the L1 tags and their Modified, Shared
or Invalid (MSI) states independently of residency in the non-inclusive,
direct-mapped L2. A read of a modified line obtains current data from
the owner. A store to a shared line revokes conflicting copies. A core
that already has write permission can complete a store locally.

The two banks allow independent misses to overlap \cite{kroft}.
Physical address bit 6 selects the bank for each 64-byte line.
Two misses 64 bytes apart can therefore overlap, whereas misses
128 bytes apart serialize in one bank. This is why the placement
experiment uses a 128-byte stride for its separate-line control.
Unrelated local hits can proceed subject to set and array conflicts.
The shared AXI master accepts up to two ordered read bursts and one
write transaction. A queue associates each returning burst with
its bank.

The 1C2T configuration uses the same fabric with the second client
idle. In 1C1T the private data cache connects each of its two banks
directly to the corresponding L2 bank.

\subsection{Operating System State}
Each logical CPU has separate exception registers, privilege state
and a 16-entry software-managed translation lookaside buffer. The
independent workers in Section~\ref{parallel} use this separation to
map identical virtual addresses to distinct physical memory. Mailboxes
and interprocessor interrupts support secondary startup. Load-linked
reservations are also per context \cite{llsc,la}. A conflicting store
from a sibling clears a reservation locally. A peer core's store
reaches the reservation through the coherence mechanism.

\section{Experimental Methodology}
\label{method}
\subsection{Reference Implementations}
We evaluate BOOM v3 and v4 at revision \code{ba03175e} in Chipyard \cite{chipyard}. We
disable floating-point execution and retain the Small, Medium, Large and
Mega integer configurations of each generation. The four sizes decode
one to four instructions per cycle and provide 32, 64, 96 and 128 ROB
entries, respectively. The two smaller configurations use 16\,KiB L1
instruction and data caches, and the two larger configurations use
32\,KiB of each. All eight systems simulate a 128\,KiB inclusive L2.
The OpenC910 system at revision \code{b91c9091} uses a single active core,
64\,KiB L1 instruction and data caches and a 1\,MiB L2.

For Zhima Lake we use processor revision \code{f6db78300a}, generated with
SpinalHDL 1.15.1 and Scala 2.13.17. The single-thread comparison uses
1C1T with a 32\,KiB instruction cache, 64\,KiB data cache and 512\,KiB L2.
We also evaluate YeXiHuCore revision \code{f0a2bcb} to control for the
instruction set, binary and processor-facing memory model.

\subsection{Workloads and Timing}
We use ten reduced integer workloads from the ChipLab performance suite
\cite{chiplab}. The working sets are small and favor cache-resident
execution. The CoreMark and Dhrystone ports replace floating-point types
with integers. CoreMark retains a pointer-sized type where required.
The bit count, CRC32 and SHA ports use 32-bit words on both ISAs.

The single-thread experiment uses Clang at \code{-O3} and identical
program inputs. Each RISC-V core executes RV64IMAC code. For the two
LoongArch systems we compile LA32R-compatible code with Clang 23.1.5,
strict alignment and an integer ABI, expanding \code{andn} into base
instructions. This restricts use of LA32S-specific operations on 1C1T.
Each program executes a warm-up pass and a timed pass with a software
correctness check. We use the elapsed counter value of the timed pass.
On Zhima Lake we identify the unique pair of retiring counter reads at
the same PC separated by the reported duration and accumulate the
retirement mask over this interval.

We checked the RISC-V RTL logs for successful termination and equal
dynamic instruction counts across all nine implementations for each
workload. The BOOM and OpenC910 testbenches use a nominal memory delay
of 40 cycles. The LoongArch systems use a common 128\,MiB AXI model in
Verilator 5.054. A read accepted at cycle $t$ becomes eligible after
$40+(t\bmod13)$ cycles. The model accepts two read bursts and one write
transaction and applies periodic backpressure. Both designs map the
reporting window uncached. The RISC-V and LoongArch testbenches differ in
bus width, queuing and timing instrumentation. We report per-task results
and geometric means without assuming equal memory service time.

\begin{table*}[t]
\caption{Single-thread RTL performance and FPGA synthesis. Rate is the geometric mean of 1C1T cycles divided by reference cycles. The last column counts workloads with fewer cycles on Zhima Lake. Slack is the worst setup slack in synthesis at 10 ns. L2 sizes refer to simulation. Only the Zhima Lake synthesis includes L2.}
\label{ref}\centering\small
\begin{tabular*}{\linewidth}{@{\extracolsep{\fill}}lrrrrrrrrrr@{}}
\toprule
Processor & L2 (KiB) & LUTs & FFs & RAM tiles & DSPs & Slack (ns) & Cycles/task & IPC & Rate & 1C1T wins\\
\midrule
\rowfile reference-rows.tex
\bottomrule
\end{tabular*}
\end{table*}

\subsection{FPGA Synthesis}
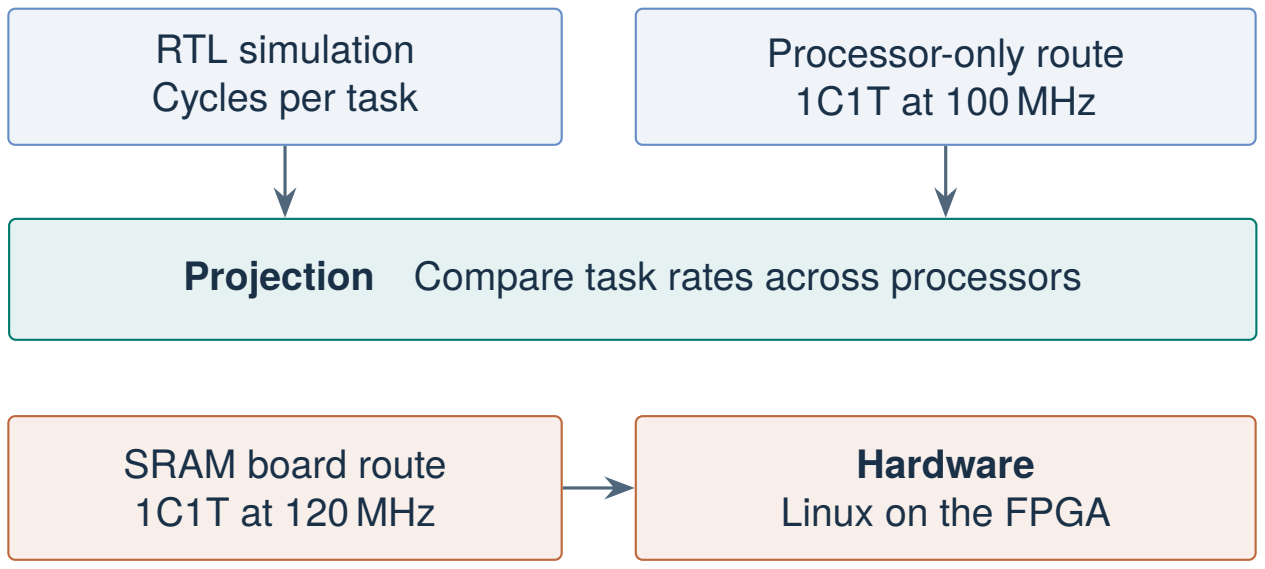
\begin{figure}[!ht]\centering
\begin{tikzpicture}[x=1cm,y=1cm,plot]
\node[blk,minimum width=3.66cm,minimum height=.90cm] (sim) at (1.93,0) {RTL simulation\\Cycles per task};
\node[blk,minimum width=4.10cm,minimum height=.90cm] (rt) at (6.30,0) {Processor-only route\\1C1T at 100\,MHz};
\node[common,minimum width=8.25cm,minimum height=.80cm] (model) at (4.23,-1.34) {\textbf{Projection}\quad Compare task rates across processors};
\draw[arr] (sim.south)--(sim.south|-model.north);
\draw[arr] (rt.south)--(rt.south|-model.north);
\node[mem,minimum width=3.66cm,minimum height=.95cm] (soc) at (1.93,-2.72) {SRAM board route\\1C1T at 120\,MHz};
\node[mem,minimum width=4.10cm,minimum height=.95cm] (os) at (6.30,-2.72) {\textbf{Hardware}\\Linux on the FPGA};
\draw[arr] (soc.east)--(os.west);
\end{tikzpicture}
\caption{Two clock measurements for 1C1T. The cross-processor
projection uses a common routing procedure. The SRAM system includes
the controller and board clock network and has its own placement.
Within-family projections use the board clocks for each configuration.}
\label{evidence}
\end{figure}

Figure~\ref{evidence} distinguishes the clock measurements we use for
processor comparisons and for board deployment.

All designs target the XC7A200T-FBG676-2 under a 10\,ns out-of-context
constraint in Vivado 2025.2. All resources are reported after synthesis unless marked as routed. The Zhima Lake boundary includes the L2
and AXI interface. For the single-thread
comparison, the BOOM tile and OpenC910 core boundaries include
their L1 caches and exclude L2. For OpenC910 synthesis we replace
floating-point and vector blocks with stubs. The resulting RTL reproduces
the full implementation's timed cycles and instruction counts on all ten
integer workloads. We count an 18\,Kb block RAM as half a 36\,Kb tile.

\subsection{Throughput and Clock Models}
We define per-cycle throughput as completed tasks per cycle. One task
is one invocation of a reduced kernel. For a pre-placement estimate
only, we convert worst synthesis setup slack $s$ in ns at 10\,ns
to $1000/(10-s)$ MHz, assuming a same-clock single-cycle path.
We retain that estimate for oversized designs and leave their routed
clocks blank.

Let $I_i$ and $C_i$ be retired instructions and cycles for task $i$,
and let $f$ be the clock frequency in MHz. The instruction retirement
rate in millions of instructions per second and task completion rate
in tasks per second are
\begin{equation}
R_{\rm inst}=f\,\mathrm{GM}_i(I_i/C_i),\qquad
R_{\rm task}=\frac{10^6 f}{\mathrm{GM}_i(C_i)}.
\end{equation}
The first multiplies instructions per cycle (IPC) by frequency. The second
accounts for differences in instruction count across binaries.
Both projections hold the simulated memory delays fixed in cycles.

We route the five single-core designs within the device's LUT budget
out of context under the same 10\,ns constraint. On each fixed route
we recheck timing on a 5\,MHz grid, accepting a point only when setup,
hold and pulse-width checks pass. This characterizes internal paths
under the default out-of-context clock model. It excludes board I/O,
physical clock distribution and integration with peripherals. We
report board timing separately.

\subsection{Changing the Hardware or the Placement}
For scaling experiments, we rebuild the ten tasks for LA32S
(\code{la32v1.0}) with Clang 23.1.5 at \code{-O3}, strict alignment
and soft float. Each worker uses a private 2\,MiB physical region at
the same virtual address. Unused contexts park in an idle loop. We
replace timing calls with stubs and simulate one and two invocations
per worker, checking each result and matching the retired instruction
counts across copies. Nine placements and ten programs at two run
lengths give 180 RTL simulations.

Let $C_r$ span the first to last retirement in the program text across
workers for $r$ invocations. We subtract the single invocation span
from the double invocation span to estimate incremental batch cycles
$D=C_2-C_1$, including any change in interference between batches.
For $k$ workers relative to one worker on a baseline $b$, aggregate
throughput per cycle scales as
\begin{equation}
S(k,b)=kD_b/D_k.
\end{equation}
We use 1C1T as the baseline when choosing a configuration and one
active CPU on 2C4T when choosing a placement. For the independent
workers we count simultaneous issue on either core in cycles with
at least one in-range retirement anywhere in the system. This event
identifies mixed issue even when dispatch selects only one thread.

\begin{table*}[t]
\caption{Clock-dependent single-thread throughput. The synthesis columns apply a delay estimate to all implementations, including designs that exceed capacity. The routed columns use only timing-checked processor implementations. MIPS denotes millions of retired instructions per second. Tasks/s is projected from the geometric mean cycle count. The final column is the reference clock needed to match 1C1T at 120\,MHz.}
\label{clocks}\centering\small
\begin{tabular*}{.96\linewidth}{@{\extracolsep{\fill}}lrrr rrr r@{}}
\toprule
& \multicolumn{3}{c}{Synthesis estimate} & \multicolumn{3}{c}{Post-route, out of context} & Break-even\\
\cmidrule(lr){2-4}\cmidrule(lr){5-7}
Processor & MHz & MIPS & Tasks/s & MHz & MIPS & Tasks/s & MHz\\
\midrule
\rowfile clock-rows.tex
\bottomrule
\end{tabular*}
\end{table*}

\subsection{Implementation Boundaries}
For multicore area comparisons, we synthesize Chipyard's
\code{DigitalTop}, including interconnect, debug logic and peripherals,
and the Zhima Lake processor through AXI. We map the Rocket data
arrays to synchronous 64-bit banks with byte writes. Direct inference
on the dual-core design used 524,608 flip-flops for these arrays alone.
The banked arrays use 16 RAM tiles and 480 LUTs. We checked the
two array widths against their original modules over 11,024 cycles
each, including initialization, readback and randomized accesses.

We implement the SRAM and DDR3 board wrappers separately from the
processor timing experiment. Board clocks refer to routed designs
under the supplied constraints. The DDR3 constraints omit external
delays on 17 inputs and 42 outputs. We use the SRAM board for all
hardware measurements.

\section{Single-Thread Performance Within the FPGA Budget}
\label{comparison}
\subsection{Throughput per Cycle}
\begin{figure}[t]\centering
\begin{tikzpicture}[x=.026cm,y=3.32cm,every node/.style={font=\footnotesize\sffamily,inner sep=3pt}]
\fill[rust!6] (134.6,.4) rectangle (300,1.53);
\foreach \y in {0.5,0.75,1,1.25,1.5}{
  \draw[grid] (20,\y)--(300,\y);
  \node[left] at (20,\y){\y};
}
\draw (20,1.53)--(20,.4)--(300,.4);
\foreach \x in {50,100,150,200,250,300}{
  \draw (\x,.4)--(\x,.37) node[below]{\x};
}
\draw[dashed,rust] (134.6,.4)--(134.6,1.53);
\node[right,text=rust] at (134.6,.59){134.6k LUT limit};
\node at (160,.16){Synthesized LUTs (thousands)};
\node[rotate=90] at (-18,.96){Tasks/cycle relative to 1C1T};
\input{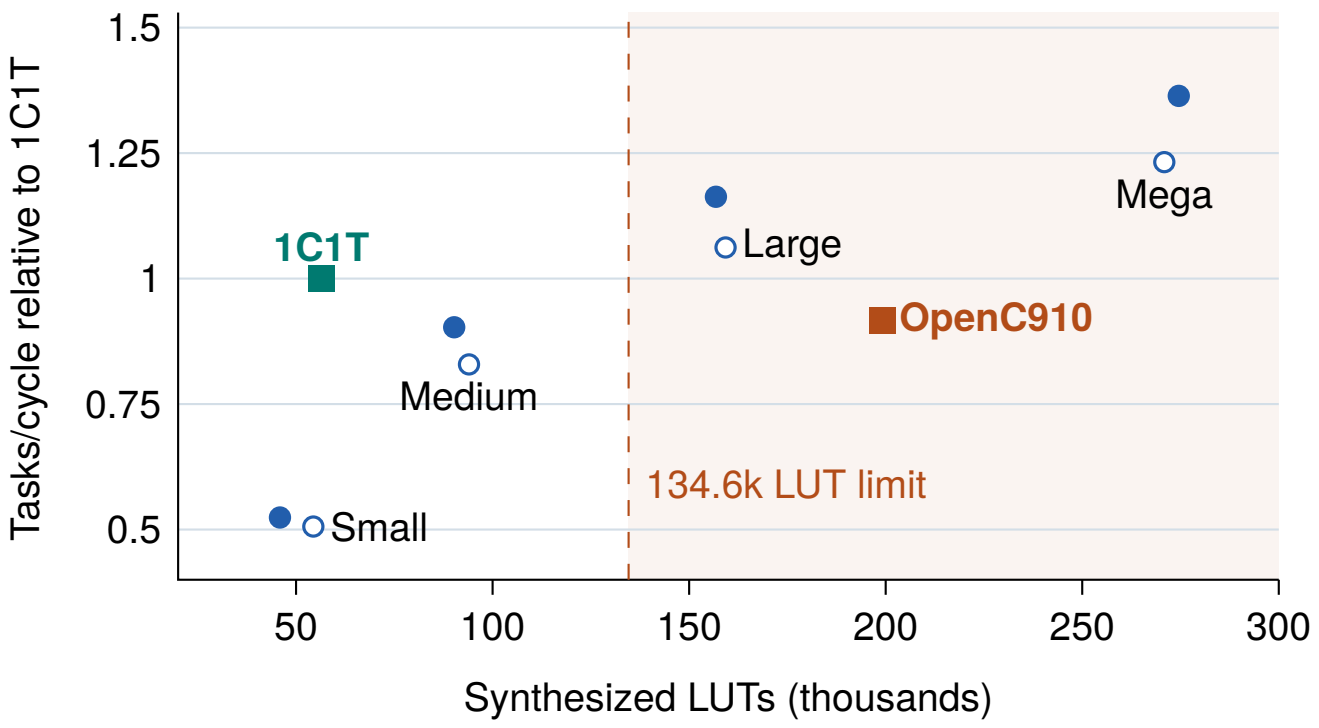}
\end{tikzpicture}
\caption{Single-thread throughput and logic use. Filled and open circles
denote BOOM v3 and v4. Squares mark 1C1T and OpenC910. Shading marks designs exceeding XC7A200T LUT
capacity. Only 1C1T includes L2 in the LUT count. Table~\ref{ref}
also reports RAM usage.}
\label{frontier}
\end{figure}

On the ten integer tasks, Zhima Lake falls between Medium and Large
in both BOOM generations (Table~\ref{ref}). The fastest reference,
BOOM v3 Mega, completes every task in fewer cycles and sustains
36.4\% higher geometric mean throughput. The cost of that advantage
is visible in Fig.~\ref{frontier}. The tile alone requires more than
twice the LUT capacity of the target FPGA. Of the BOOM tiles that fit,
v3 Medium comes closest to 1C1T, which completes 10.7\% more work
per cycle.

\begin{table}[t]
\caption{Warm cycles per task. M and L denote BOOM Medium and Large. The full data include both generations at all four sizes.}
\label{tasks}\centering\footnotesize
\begin{tabular*}{\linewidth}{@{\extracolsep{\fill}}lrrrrr@{}}
\toprule
Workload & 1C1T & v3 M & v3 L & v4 L & C910\\
\midrule
\rowfile tasks-rows.tex
\bottomrule
\end{tabular*}
\end{table}
\begin{figure}[!ht]\centering
\begin{tikzpicture}[x=6.45cm,y=.417cm,plot]
\foreach \x in {0.8,1.0,1.2,1.4,1.6}{
  \draw[grid] (\x,.5)--(\x,-9.48) node[below]{\x};
}
\draw[slate,dashed] (1,.5)--(1,-9.48);
\draw[ocean,thick,fill=white] (.49,1.22) circle (2pt);
\node[anchor=west] at (.51,1.22) {IPC ratio};
\fill[sea] (.90,1.22) ++(-2.1pt,-2.1pt) rectangle ++(4.2pt,4.2pt);
\node[anchor=west] at (.92,1.22) {Task rate ratio};
\newcommand{\workrow}[4]{
  \node[anchor=east] at (.68,-#1) {#2};
  \draw[line width=1pt,slate!60] (#3,{-#1+.15})--(#4,{-#1-.15});
  \draw[ocean,thick,fill=white] (#3,{-#1+.15}) circle (2pt);
  \fill[sea] (#4,{-#1-.15}) ++(-2.1pt,-2.1pt) rectangle ++(4.2pt,4.2pt);
}
\input{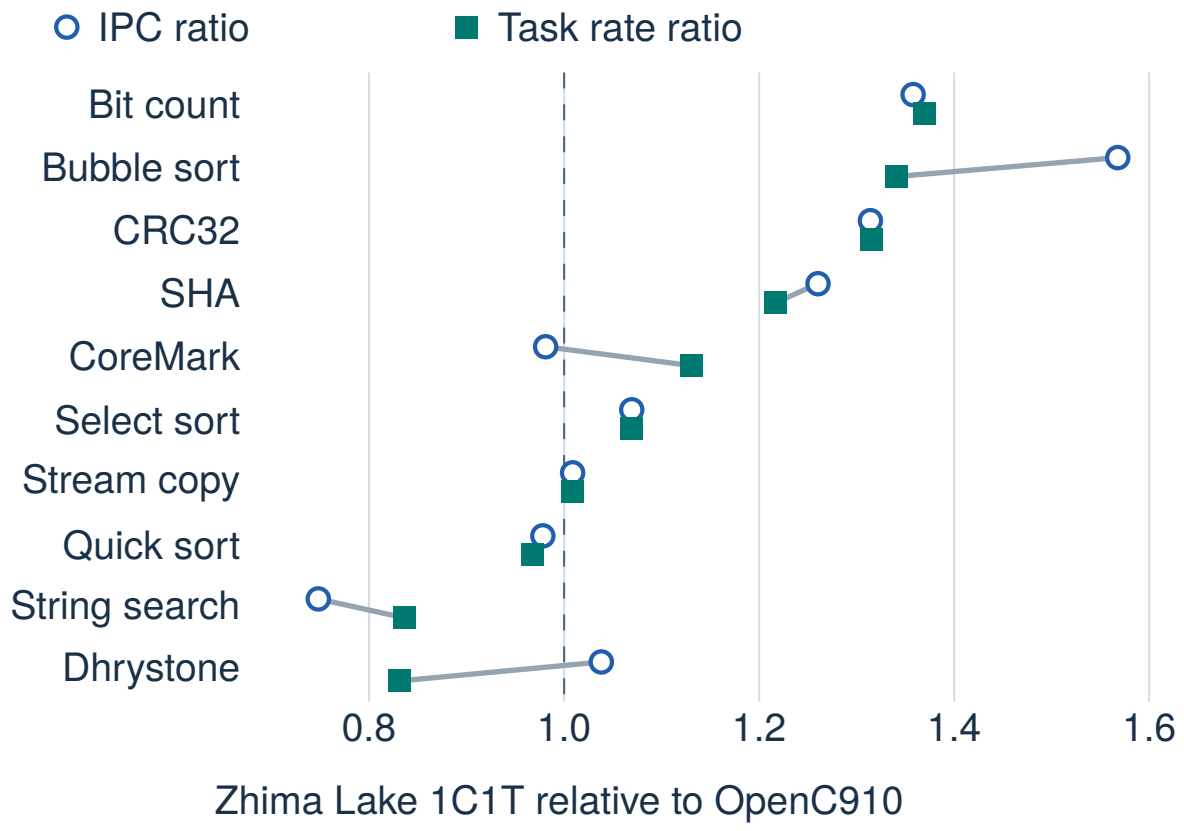}
\node at (.995,-11.1) {Zhima Lake 1C1T relative to OpenC910};
\end{tikzpicture}
\caption{Retiring instructions versus completing work. For each
program, the square equals the circle divided by the ratio of dynamic
instruction counts. Marks on opposite sides of parity indicate a
reversal between IPC and per-cycle task throughput.}
\label{work}
\end{figure}

OpenC910 trails 1C1T by cycle count on seven tasks. The geometric
mean rate ratio favors 1C1T by 9.2\%, but the program-level results
show why comparing IPC alone can give the wrong answer
(Table~\ref{tasks} and Fig.~\ref{work}). On Dhrystone, 1C1T retires 1.85 instructions per
cycle against OpenC910's 1.78. The LoongArch binary executes 5,807
instructions against 4,652, enough to reverse the ranking on
completion time.
CoreMark shows the opposite pattern. Its LoongArch binary retires
13.3\% fewer instructions, so 1C1T finishes sooner despite slightly
lower IPC. In bit count, the two markers nearly coincide because the
binaries differ by less than 1\% in
instruction count. Here 1C1T sustains 2.09 instructions per cycle
against OpenC910's 1.54. Bubble sort has the largest IPC advantage
for 1C1T, but the LoongArch code executes 16.9\% more instructions.
Bit count therefore has the larger task rate advantage.

\subsection{Logic and Storage}
The two Small tiles use fewer LUTs than 1C1T but sustain about half
its throughput. Moving from v3 Medium to 1C1T saves 33,771 LUTs
while consuming 142 additional RAM tiles. This distinction matters
for the next step of adding a second core. The 1C1T processor
already consumes 52.1\% of the available RAM, including the L2.
The dual-core configurations share a smaller L2 and reduce each
core's L1D capacity (Table~\ref{profiles}). The two Large tiles,
both Mega tiles and OpenC910 exceed the LUT limit even with the
L2 outside their synthesis boundaries.

\subsection{From Cycles to Time}

Frequency widens the gap between the two fastest implementations
that fit. The processor-only routes pass at 100\,MHz for 1C1T and
55\,MHz for BOOM v3 Medium. Combining those clocks with simulated
cycle counts gives a projected task rate ratio of
$1.107\times100/55=2.01$ (Table~\ref{clocks}). The 120\,MHz board
implementation uses a separate placement and clock constraint.

For a design too large to route, we can instead ask how fast it
would have to run to match 1C1T at 120\,MHz. Multiplying 120\,MHz
by the ratio of reference cycles to 1C1T cycles gives 88.0\,MHz for
v3 Mega and 131.1\,MHz for OpenC910. These thresholds specify the
comparison a larger device would need to test.

\subsection{Same-Binary Comparison}
To remove differences in code generation, we run the same LoongArch
images on 1C1T and YeXiHuCore with a common AXI model. Here 1C1T achieves 1.025\mult{} the geometric mean rate of
YeXiHuCore, winning seven tasks. The small aggregate difference covers a gain on SHA
(63,195 versus 72,689 cycles) and a loss on string search (40,853
versus 37,539). Bubble sort and Dhrystone differ by less than 0.3\%. The 1C1T processor uses 38.8\% fewer
LUTs and 88 additional RAM tiles (Table~\ref{area}).
String search also favors BOOM v3 Medium and OpenC910. The 1C1T deficit
persists after matching the instruction stream, making it a useful
case for investigating the core and memory system together.

\section{Scaling Within One FPGA}
\label{parallel}
\subsection{Trading Window Capacity for More Workers}
The four builds offer two ways to use the available logic. A single
worker can draw on a larger window and cache at 120\,MHz. Alternatively,
several workers can advance at a lower clock, each with fewer
resources. We compare all four builds using the same LA32S binary for
each task and one independent copy per logical CPU.

\begin{figure}[!ht]\centering
\begin{tikzpicture}[x=3.56cm,y=1cm,plot]
\foreach \x in {0,0.5,1.0,1.5}{
  \draw[grid] (\x,.51)--(\x,-2.60) node[below] {\x};
}
\fill[ocean] (-.5,.84) rectangle ++(.085,.18);
\node[anchor=west] at (-.4,.93) {Per cycle};
\fill[sea] (.31,.84) rectangle ++(.085,.18);
\node[anchor=west] at (.41,.93) {At board clocks};
\newcommand{\ratepair}[5]{
  \node[align=right,anchor=east] at (-.035,{-1.06*#1}) {\textbf{#2}\\#3\,MHz};
  \foreach \dy/\col/\v in {.18/ocean/#4,-.18/sea/#5}{
    \fill[\col] (0,{-1.06*#1+\dy-.14}) rectangle (\v,{-1.06*#1+\dy+.14});
    \node[anchor=west,fill=white,inner sep=1.1pt,xshift=1pt] at (\v,{-1.06*#1+\dy}) {\v};
  }
}
\input{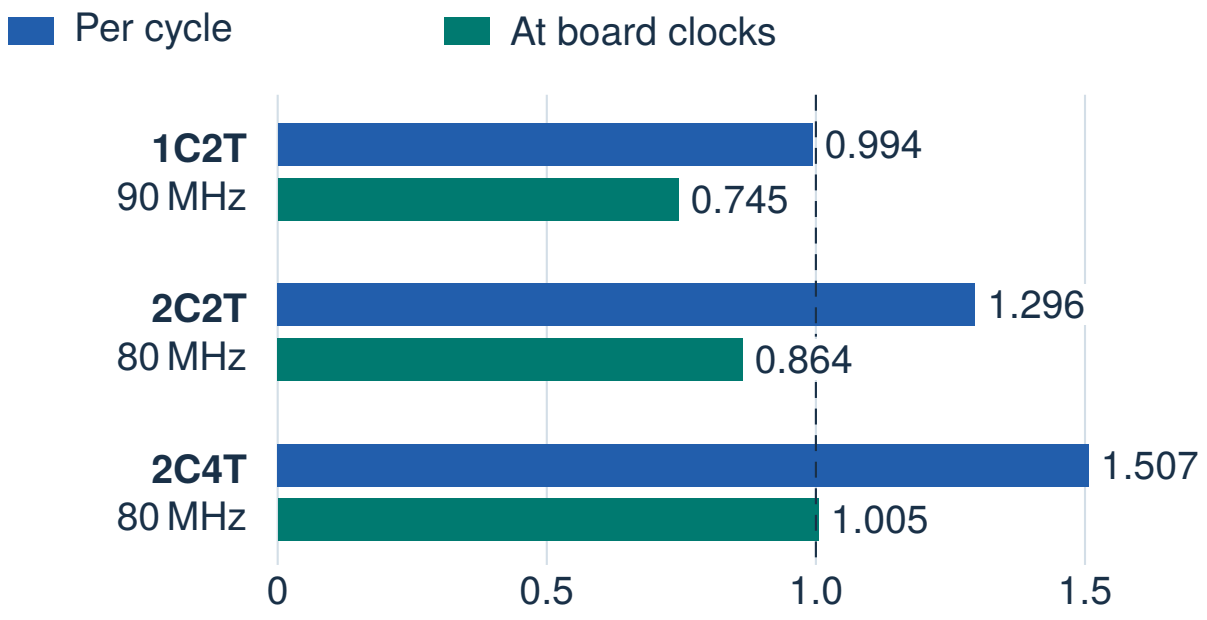}
\draw[densely dashed,ink] (1,.51)--(1,-1.09) (1,-1.39)--(1,-2.60);
\end{tikzpicture}
\caption{Scaling from one worker on 1C1T to one per logical CPU.
Blue bars compare work per cycle. Green bars project work per second
by applying the routed board clocks, with 1C1T at 120\,MHz.
The dashed line marks parity in each comparison.}
\label{rate}
\end{figure}

The two builds with two logical CPUs use nearly the same number of
LUTs. Their behavior differs substantially. With both CPUs active,
2C2T completes 29.6\% more work per cycle than 1C1T, whereas 1C2T
roughly matches it (Fig.~\ref{rate}). Applying the board clocks
puts both below 1C1T. Four workers on 2C4T bring the projected rate
back to parity. To see why, we can separate the cost of shrinking
the core from the gain of keeping more contexts busy.

\begin{table}[!ht]
\caption{Aggregate rates relative to 1C1T. The first four data columns are per cycle. Solo activates only CPU 0. The last column projects the four-worker rate at 80\,MHz relative to 1C1T at 120\,MHz.}
\label{scale}\centering\footnotesize
\begin{tabular*}{\linewidth}{@{\extracolsep{\fill}}lrrrrr@{}}
\toprule
Program &1C2T &2C2T &2C4T &2C4T solo &80/120\\
\midrule
\rowfile scale-rows.tex
\bottomrule
\end{tabular*}
\end{table}

One active context on 2C4T delivers 0.533\mult{} the per-cycle rate
of 1C1T. It has fewer issue and memory slots, shorter prediction
histories and a smaller cache hierarchy even while its siblings are
idle. Activating all four contexts on the same hardware multiplies
that rate by 2.830, reaching 1.507\mult{}
the throughput per cycle of 1C1T. The clock ratio almost exactly
cancels that gain. At 80 and 120\,MHz, the projected rate ratio is
$1.507\times80/120=1.005$.

The average masks substantial differences across programs
(Table~\ref{scale}). At those clocks, 2C4T leads on four tasks, by
as much as 47.7\% on bit count, and trails on six, by as much as
31.3\% on CRC32. Even with just two workers, the choice matters.
A second worker adds 23.1\% to the solo throughput of 1C2T and
97.0\% to that of 2C2T. Comparing those two builds would conflate
placement with changes in window sizes, caches and clocks. We can
make the placement comparison directly within 2C4T.

\subsection{Logic Cost of Replicating Cores}
\begin{table}[!ht]\centering
\caption{Integer systems with shared L2 after synthesis. L1I and L1D
capacities are per core in KiB. The Chipyard systems include peripherals.
The Zhima Lake systems end at AXI.}
\label{multicore}\footnotesize
\begin{tabular*}{\linewidth}{@{\extracolsep{\fill}}llrrrr@{}}
\toprule
System & I/D & LUTs & FFs & RAM & DSPs\\
\midrule
\rowfile multicore-rows.tex
\bottomrule
\end{tabular*}
\end{table}

For experiments that vary the number of private caches, four RV32
Rocket cores provide four L1D clients for 62,881 LUTs
(Table~\ref{multicore}). Two RV64 BOOM v3 Small cores provide
out-of-order execution with one decode slot per core. The resulting Chipyard system
uses 1,567 fewer LUTs than Zhima Lake 2C4T at the respective
boundaries in Section~\ref{method}. What distinguishes 2C4T for the following
experiment is the ability to vary the number of active contexts
from two to four while keeping two cache clients and the same writers.

\section{Case Study: Thread Placement and Cache Lines}
\label{case}
\subsection{Independent Workers}
Two workers can compete for execution slots on one core or for
ownership of a cache line across cores. Which placement wins when
the program changes from private computation to shared writes?
We hold the 2C4T hardware fixed and start with private data.

\begin{figure}[t]\centering
\begin{tikzpicture}[x=1cm,y=.64cm]
\foreach \y/\name/\mask/\value in {3/{One worker}/1/1.000,2/{Two siblings}/3/1.465,1/{Two cores}/5/1.998,0/{Four workers}/15/2.830}{
\node[anchor=east,font=\footnotesize] at (-.13,\y) {\name};
\foreach \j in {0,1}{
\draw[slate,rounded corners=1pt] ({.78*\j-.06},\y-.29) rectangle ({.78*\j+.62},\y+.29);
\foreach \i in {0,1}{
\pgfmathtruncatemacro{\cpu}{2*\j+\i}
\pgfmathtruncatemacro{\ison}{mod(floor(\mask/(2^\cpu)),2)}
\ifnum\ison=1 \def\bg{ocean}\def\fg{white}\else\def\bg{white}\def\fg{slate}\fi
\node[text=\fg,fill=\bg,inner sep=0pt,minimum width=2.8mm,minimum height=2.8mm,font=\sffamily\scriptsize] at ({.78*\j+.125+.305*\i},\y) {\cpu};
}}
\fill[sea] (1.66,\y-.21) rectangle ({1.66+1.35*\value},\y+.21);
\node[anchor=west,font=\footnotesize] at ({1.66+1.35*\value},\y) {\value\mult};
}
\draw[densely dashed,slate] (3.01,-.45)--(3.01,3.45);
\end{tikzpicture}
\caption{Throughput per cycle on 2C4T normalized to CPU 0 alone. Boxes group logical CPUs by core. Filled cells indicate active workers.}
\label{place}
\end{figure}
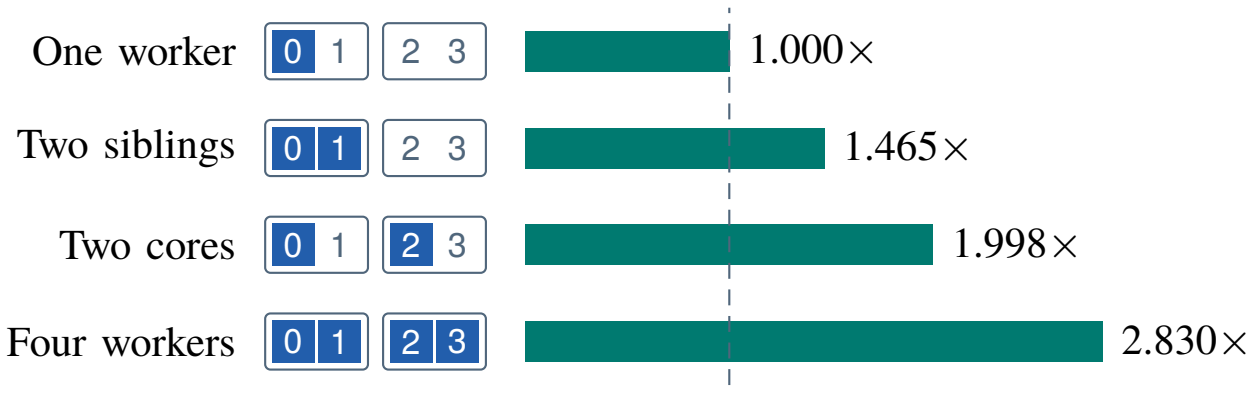

Moving the second worker from CPU 1 to CPU 2 gives it a separate
core and raises combined throughput by 36.4\% (Fig.~\ref{place}).
SMT can still improve on this placement. With both cores
occupied, adding a sibling on each raises throughput by a further
41.6\%, ranging from 3.7\% on CRC32 to 65.6\% on string search.

The issue trace distinguishes SMT from alternating between threads.
In two invocations of bit count on CPUs 0 and 1, the core issues
from both threads in 24,844 sampled cycles. This count falls to zero
on CPUs 0 and 2. Across all ten tasks at both run lengths we observe
mixed issue in every sibling run and in none of the runs with one
worker per core.

\subsection{False Sharing Reverses the Preferred Placement}
Now the two workers take turns writing distinct 32-bit words, with
32 stores apiece. We place the words either 4 bytes apart on one
64-byte line or 128 bytes apart on different lines in the same bank.
Uncached mailboxes and \code{dbar} enforce alternation. CPU 0 checks
both final values. An RTL observer counts dirty lines received from
the peer L1 for the two addresses, stopping before readback.

\begin{figure}[t]\centering
\begin{tikzpicture}[x=.45cm,y=.59cm,every node/.style={font=\footnotesize\sffamily,inner sep=2pt}]
\foreach \x in {0,4,8,12}{
  \draw[grid] (\x,-.46)--(\x,1.43) (\x,2.18)--(\x,4.04);
  \node[below] at (\x,-.48){\x};
}
\node[below] at (6,-1.05){Completion time (thousands of cycles)};
\node[right] at (-4.57,4.52){\textbf{One line}\quad 4 bytes apart};
\node[right] at (-4.57,1.87){\textbf{Two lines}\quad 128 bytes apart};
\newcommand{\drawbar}[5]{
  \node[left] at (0,#2){#1};
  \fill[#4] (0,#2-.365) rectangle (#3,#2+.365);
  \node[right] at (#3,#2){#5};
}
\input{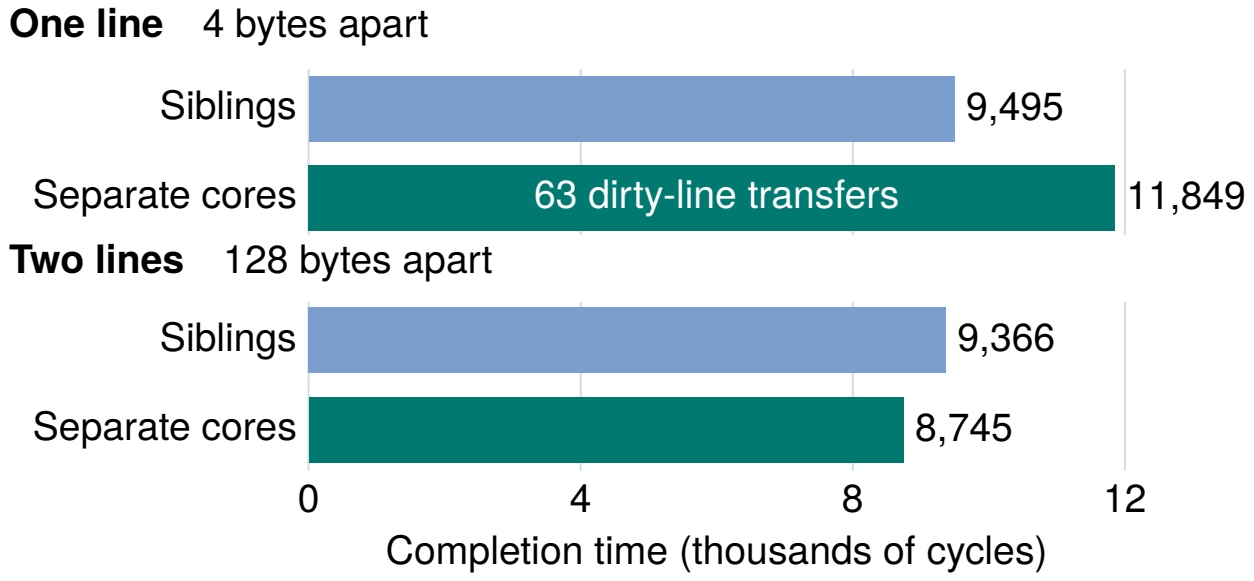}
\node[white] at (6,2.6){63 dirty-line transfers};
\end{tikzpicture}
\caption{Alternating writers on 2C4T. Bars include startup,
synchronization and verification at a 40-cycle base AXI delay.
Only the separate cores writing one line transfer dirty data
during the store phase.}
\label{sharing}
\end{figure}

When the words occupy separate lines, the two cores finish 6.6\%
sooner than the siblings (Fig.~\ref{sharing}). Reducing the spacing
to 4 bytes makes the same two cores take 24.8\% longer than the
siblings. The first store obtains the line. Each of the next 63
stores changes the writer and transfers the dirty line to the other
core, although neither worker writes the other's word \cite{false}.
Siblings keep the writable copy in their shared L1D. The transfer
counts and placement rankings persist at base delays of 1 and 103
cycles.

\subsection{Does Sibling Activity Change the Cost of the Exchange?}
Keeping the two writers on CPUs 0 and 2 and the words on one line
fixes the number of transfers at 63. We can now change the execution
pressure without moving either writer. CPUs 1 and 3 either park or
loop over four independent integer increments and a branch.

We measure elapsed cycles between the first and last transfers, counting
mixed issue throughout this interval regardless of retirement.
With idle siblings the exchange takes 7,332 cycles. Active siblings
extend it to 7,912 cycles, a 7.9\% increase, with mixed issue in 139
cycles on one core and 171 on the other. We observe the same counts
at all three base delays. Thus identical traffic counts can accompany
different execution times. The interval also includes the instructions
and synchronization that separate successive requests.

\subsection{Reservation Invalidation in RTL Simulation}
In the writer experiment, different words on one line interfere
through ownership changes. Does a store to the other word also
invalidate a load-linked reservation when both threads share a cache? CPU 0 executes
\code{ll.w} on an initially zero word $X$ at a 64-byte boundary.
CPU 1 (sibling) or CPU 2 (peer core) stores 7 at a displacement of
0, 4 or 64 bytes. CPU 0 then attempts to write 9 with \code{sc.w}.
Uncached mailboxes and \code{dbar} instructions order the interfering
store between the two operations.

Both placements invalidate the reservation for stores within the line.
The conditional store fails even at
offset 4, where the value at $X$ remains zero. It succeeds for offset
64 in these tests. Both writer placements produce the same outcomes
at base read delays of 1, 40 and 103 cycles. All 18 simulations check
the return code and both memory locations.

\subsection{Reproducing the Placement Tests}
The \href{https://github.com/SandevistanHDL/zhima-lake-platform/tree/9545d67de3d884146153dc1449350a9844327dbf/experiments}{\textcolor{ocean}{experiments directory}} in the FPGA platform repository
contains the assembly programs, AXI model, Verilator drivers and CSV
measurements. Given the 2C4T Verilog from \code{zhima.Generate},
the script \code{lab/sharing.sh} in that directory adds an
observer to a simulation copy and runs the writer and interference
experiments. The observer samples dirty-line completions and the
per-core mixed-issue indicators. The same generated processor runs
the reservation tests with \code{lab/run.sh}. Both experiments run
without a kernel or FPGA toolchain.

\section{Deployment on an Artix-7 FPGA}
\subsection{From the Processor to the Board}
\begin{table}[t]\centering
\caption{Processor synthesis including cache hierarchy and AXI interface. The device provides 134,600 LUTs, 269,200 flip-flops, 365 RAM tiles and 740 DSPs.}
\label{area}\footnotesize
\begin{tabular*}{\linewidth}{@{\extracolsep{\fill}}lrrrrr@{}}
\toprule
System & LUTs & LUT share & FFs & RAM tiles & DSPs\\
\midrule
\rowfile area-rows.tex
\bottomrule
\end{tabular*}
\end{table}
Moving from 1C1T to 2C4T leaves just under a fifth of the device's
LUTs for board integration (Table~\ref{area}). The two configurations with two
logical CPUs differ by 1,439 LUTs, but 1C2T uses 18 more RAM tiles. Despite supporting twice as many contexts, 2C4T uses fewer RAM
tiles than either two-thread system.

We connect each generated processor to two memory systems. The
Type-6 board has two asynchronous SRAMs of 4\,MiB each. Queues carry
requests and responses across the clock boundary to a controller
that services one transaction at a time. The ChipLab team design
uses 128\,MiB DDR3 with a 100\,MHz system clock and a 200\,MHz
reference clock.
\begin{table}[t]
\caption{Board implementations after routing. Clocks are CPU and interface frequencies in MHz. The DDR3 interface column gives the system clock. Worst setup and hold slacks are in ns. An asterisk marks the revised reset distribution. Negative setup slack denotes a failed implementation.}
\label{boards}\centering\footnotesize
\begin{tabular*}{\linewidth}{@{\extracolsep{\fill}}llrrrrr@{}}
\toprule
Board & Profile & MHz & LUTs & RAM & WNS & WHS\\
\midrule
\rowfile board-rows.tex
\bottomrule
\end{tabular*}
\end{table}

Both integrations meet the processor targets of 120\,MHz for
1C1T and 80\,MHz for 2C4T (Table~\ref{boards}). At four threads,
the SRAM implementation occupies 107,386 LUTs. The DDR3 system
uses 124,258, leaving 10,342 LUTs. The tightest passing DDR3 route
is 1C1T with 2\,ps of setup slack.

On the SRAM board the first 1C1T routes missed the 120\,MHz target
at both interface clocks. After adding a global buffer on reset and
rerunning placement and routing, the 120/48\,MHz design passed.
The 2C4T SRAM build uses Vivado's \code{AltSpreadLogic\_high}
placement directive.

\subsection{System Tests}
A short program writes a signature to physical address \code{0x100}.
All eight combinations of board wrapper and processor configuration
produced the expected value in RTL simulation. The SRAM tests exercise
the boot ROM, clock-domain bridge and behavioral SRAM. The team tests
terminate at the wrapper's AXI interface and exclude the DDR3 PHY.

The system test uses Linux 7.2.3 with local LA32S platform
and SMP patches, a BusyBox 1.36.1 initramfs and a modeled UART. We attach the same
128\,MiB memory model with a 36-cycle base latency and one worker per logical CPU.
Each worker writes a distinct pattern at 64-byte intervals throughout a private
1\,MiB allocation, performs 4,096 atomic increments on a shared word and verifies
its private data. The parent checks the final count. A separate shell command
checks serial input and output.
All four RTL configurations booted the kernel, brought up the expected
number of logical CPUs, ran the affinity-pinned workers and echoed
the expected shell result. The final shared counts were 4,096 for
1C1T, 8,192 for both two-thread configurations and 16,384 for 2C4T.

\subsection{Linux Measurements on the SRAM Board}
All four configurations booted Linux from SRAM. On 1C1T at 120\,MHz,
Linux 7.2.3 ran 19 integer programs from Embench and returned to
the command loop. The systems with multiple logical CPUs booted a
locally adapted 5.14.0-rc2 kernel. The 2C4T configuration also booted
Linux 7.2.3. We verified online CPUs, per-CPU timers and interprocessor
interrupts in each multiprocessor run. Workers pinned to the online
CPUs made 1,024 atomic increments apiece, reaching 2,048 or 4,096
in all ten trials.

\begin{figure}[!ht]\centering
\begin{tikzpicture}[x=.0086cm,y=1cm,plot]
\foreach \x in {200,400,600,800}{
  \draw[grid] (\x,.36)--(\x,-1.90) node[below]{\x};
}
\draw[ocean,thick,fill=white] (-140,.72) circle (2.3pt);
\node[anchor=west] at (-125,.72) {One worker};
\fill[sea] (220,.72) ++(-2.3pt,-2.3pt) rectangle ++(4.6pt,4.6pt);
\node[anchor=west] at (235,.72) {All logical CPUs};
\newcommand{\boardpair}[5]{
  \node[anchor=east,align=right] at (-5,{-.77*#1}) {\textbf{#2}\\#3\,MHz};
  \draw[slate!55,line width=1.25pt] (#4,{-.77*#1})--(#5,{-.77*#1});
  \draw[ocean,thick,fill=white] (#4,{-.77*#1}) circle (2.3pt);
  \node[anchor=east,fill=white,xshift=-2pt] at (#4,{-.77*#1}) {#4};
  \fill[sea] (#5,{-.77*#1}) ++(-2.3pt,-2.3pt) rectangle ++(4.6pt,4.6pt);
  \node[anchor=west,fill=white,xshift=2pt] at (#5,{-.77*#1}) {#5};
}
\input{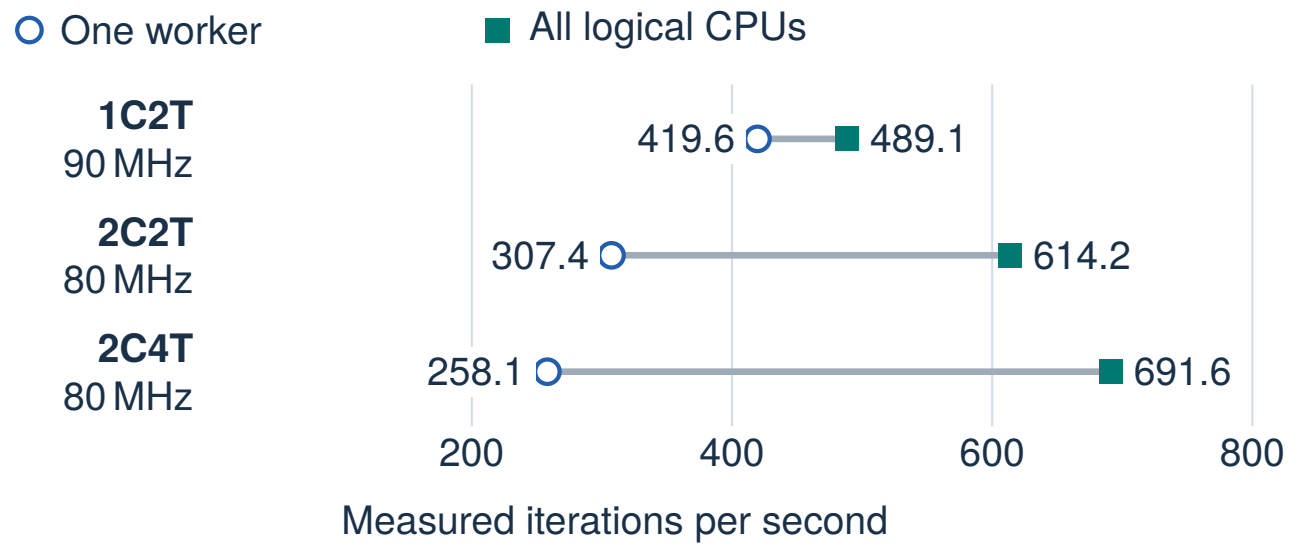}
\node at (310,-2.55) {Measured iterations per second};
\end{tikzpicture}
\caption{Linux measurements on the SRAM board. Each worker
runs 4,000 iterations of the local CoreMark port. Segments connect
the single-worker and fully occupied runs on the same bitstream.}
\label{onboard}
\end{figure}

The two ways of building a two-CPU machine also differ on the board
(Fig.~\ref{onboard}). Under Linux 5.14, a single worker on 1C2T
completes 36.5\% more iterations per second than on 2C2T. Running
a second copy reverses the ordering. The two independent cores of
2C2T now deliver 25.6\% more aggregate throughput than 1C2T.
These measurements include the OS and physical SRAM controller.

On 2C4T, two workers deliver 344.6 iterations per second on one
core and 514.2 on separate cores. Using all four contexts brings
the rate to 2.68\mult{} that of one worker. The ordering agrees
with the independent-worker simulations in Fig.~\ref{place}.

\section{Limitations}
The integer workloads have small working sets. The cross-ISA
comparisons include differences in code generation, ABI and memory
service, and the area comparisons include different synthesis
boundaries. They characterize the implementations tested. The
clock projections hold memory delays fixed in cycles and use one
route per operating point. We timed each board placement once under Linux, including OS activity.
The local benchmark ports yield no official scores.

The alternating writers impose a change of owner on every store
after the first when they share a line across cores. Real applications
can make several updates before another core writes. Padding also
changes the set index and footprint, so the time difference measures
the whole exchange. The reservation tests check specific interleavings
and leave general memory-model conformance open.

\section{Conclusion}
For a researcher modifying an out-of-order pipeline, the space left
after integrating the processor matters as much as the space it
occupies. The 120\,MHz single-thread SRAM system leaves 77,259 LUTs
and 174 RAM tiles available on the XC7A200T. Its execution engine
delivers per-cycle throughput between BOOM Medium and Large on
our integer workloads. The same generator can spend much of the
remaining logic on a second coherent core and additional contexts,
while keeping the ISA, board interface and software environment
in common.

The choice of configuration depends on the code. At the board
clocks, the four-worker design has a projected advantage of 47.7\%
on bit count and a deficit of 31.3\% on CRC32. The near tie in their
aggregate rates hides both outcomes. Zhima Lake lets researchers
follow a change from the instructions issued in RTL to the resources
and clock of a working Linux system on one FPGA.

\end{document}